\documentclass[runningheads]{llncs}
\usepackage[T1]{fontenc}
\usepackage{graphicx}
\usepackage{booktabs}
\usepackage{amsmath}
\usepackage{microtype}
\usepackage{cite}
\usepackage{xcolor}
\PassOptionsToPackage{colorlinks,linkcolor=blue,citecolor=blue,urlcolor=blue}{hyperref}
\usepackage{orcidlink}
\usepackage{hyperref}
\input{numbers}
\newcommand{\B}[1]{#1\,B}
\newcommand{\KB}[1]{#1\,KB}

\begin{document}

\title{Count Bytes, Not Vectors}
\subtitle{At Equal Storage, Many Low-Bit Vectors Beat Few Full-Precision Ones}
\titlerunning{Count Bytes, Not Vectors}
\author{Umut Halil\inst{1}\orcidlink{0009-0003-7620-0105}\thanks{Both authors contributed equally.} \and
Max Riffi-Aslett\inst{2}\orcidlink{0009-0004-2683-5652}}
\authorrunning{U. Halil and M. Riffi-Aslett}
\institute{JPMorgan Chase\\
\email{umut.halil@jpmorgan.com} \and
Imperial College London, London, UK\\
\email{m.riffi-aslett25@imperial.ac.uk}}

\maketitle

\begin{abstract}
Late-interaction retrievers such as ColPali store about a thousand vectors per page, totalling \KB{\val{pagekb}} in bf16.
A page's size in bits is its number of vectors $\times$ dimensions per vector $\times$ bits per dimension, so a
compressor can reduce any of the three. With the dimensions fixed by the retriever, most compressors either keep fewer
vectors or store every vector in fewer bits, and are evaluated on that axis alone. We compare compressors at equal
bytes per page, from \B{256} to \KB{16}. When k-means merges each page's vectors into centroids, storing more
centroids at 1--2 bits per dimension beats storing fewer centroids in bf16 at every budget up to \KB{4}. On ViDoRe v1 at
\KB{1}, 64 centroids at 1 bit score \val{v1-d116-1024-u} nDCG@5 points above 4 centroids in bf16. The effect holds
for a second retriever and on ViDoRe v2 and v3. No
compressor we test, whether it prunes, merges or quantises, significantly beats k-means with 1-bit centroids at
any budget.
\keywords{Visual document retrieval \and Late interaction \and Index compression \and Quantisation}
\end{abstract}

\section{Introduction}
\label{sec:intro}

Late-interaction retrievers encode each page as a set of vectors and score a query by MaxSim~\cite{colbert2020}. ColPali~\cite{colpali2024} cuts each page image into a $32 \times 32$ grid of patches and stores one
\val{dim}-dimensional vector per patch, plus a few for its text prompt: \val{nvec} vectors per page, totalling
\KB{\val{pagekb}} in bf16.

\begin{figure}[t]
\centering
\includegraphics[width=\textwidth]{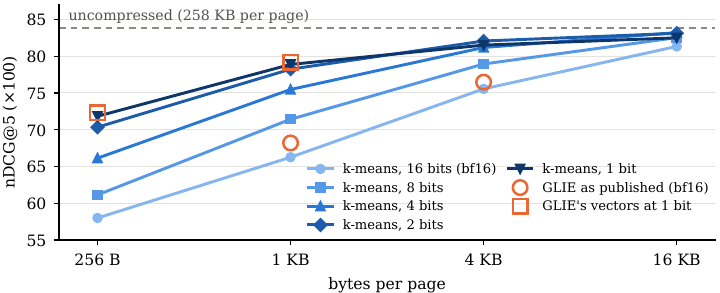}
\caption{Trading bits for vectors (ColPali, ViDoRe v1). Each blue line stores k-means centroids at a fixed number of
bits per dimension, therefore given a fixed budget fewer bits allow for more centroids (at \KB{1}, 4 in bf16 or 64 at 1 bit). Up to \KB{1},
every halving of the bits raises nDCG@5; up to \KB{4}, 1 bit beats bf16. Orange: GLIE as published, and GLIE's
vectors stored at 1 bit.}
\label{fig:bits}
\end{figure}

Methods that reduce the size of the index, which we call \emph{compressors}, take the vectors the retriever produced for a
page and store something smaller in their place. A page takes $k \times d \times b$ bits, with $k$
vectors per page, $d$ dimensions per vector and $b$ bits per dimension, so a compressor can reduce any of
the three.

Most published compressors either keep fewer vectors or store every vector in fewer bits (\autoref{sec:related}).
Each is then compared only with methods that reduce the same axis: methods that keep fewer vectors are compared at
the same number of vectors, and methods that store fewer bits at the same bits per dimension. GLIE and Light-ColPali
even call quantisation orthogonal to their work~\cite{glie2026,lightcolpali2025}. So no published comparison answers
the question that a storage-limited deployment faces: \emph{for a fixed number of bytes per page, should we keep more vectors or more
bits per vector?}

We answer it by comparing methods at equal bytes per page. As a simple way to reduce both, we compress every page in
two steps. First k-means merges its vectors into centroids, then each centroid is stored with fewer bits per dimension. Each
halving of the bits doubles the number of centroids that fit in the same bytes. With ColPali on ViDoRe v1 we find:
\begin{itemize}
\item \emph{Fewer bits cost less retrieval quality than fewer vectors.} Up to \KB{4} per page, many centroids at
  1--2 bits beat a few in bf16 at every budget (\autoref{fig:bits}). At \KB{1}, \val{ratioOneKB}$\times$ smaller
  than the uncompressed index, 64 centroids at 1 bit keep \val{v1-ret-km1-1024}\% of its nDCG@5 and score
  \val{v1-d116-1024-u} points more than 4 centroids in bf16. The result holds for a second retriever, ColQwen2, and on
  the harder ViDoRe v2 and v3.
\item \emph{A method that wins at equal vectors can lose at equal bytes.} GLIE, a recent compressor that learns to refine
  k-means centroids, beats bf16 k-means by \val{v1-glie-km16-1024-u} points when both keep four vectors. But four
  bf16 vectors fill \KB{1}, and at that size GLIE scores \val{v1-ref-glie-1024-u} points below 64 k-means centroids
  at 1 bit. Stored at 1 bit, GLIE's own vectors close this gap. No compressor we test, whether it prunes, merges or
  quantises, significantly beats k-means with 1-bit centroids.
\end{itemize}

\section{Related Work}
\label{sec:related}

\paragraph{Keeping fewer vectors.} Pruning keeps the vectors
that the encoder's attention marks as important~\cite{docpruner2025,sap2026}. Merging and pooling combine groups of
similar vectors into one, as k-means does~\cite{tokenpooling2024,lightcolpali2025,prunemerge2026,marginmerge2026,anchorfold2026,colchunk2026}.
GLIE starts from k-means centroids, refines them with a small network, and adds a decoder that re-expands them for
re-ranking~\cite{glie2026}. All of these store the vectors they keep at full precision.

\paragraph{Storing fewer bits.} These methods keep every vector but store each one in fewer bits. Binary
quantisation keeps only the sign of each dimension~\cite{vespa2024,mixedbread2026}. Other methods use a
\emph{codebook}, a list of centroids found by running k-means over vectors from the whole corpus, much like the
256-colour palette of a GIF image. ColBERTv2 and PLAID store each vector as the ID, or list position, of its nearest
centroid, plus the vector's difference from that centroid at 1 or 2 bits per dimension~\cite{colbertv2,plaid2022}.
Product quantisation (PQ) splits each vector into sub-vectors, gives each sub-vector position its own codebook, and stores one ID per
sub-vector~\cite{jegou2011pq,emvb2024,colbertsar2026}. CrossQ instead learns a quantiser trained for
retrieval~\cite{crossq2026}.

\paragraph{Reducing both.} A few systems do both, each at one fixed number of bits. Token
pooling~\cite{tokenpooling2024} merges vectors in PLAID indexes stored at 2 bits per dimension,
HPC-ColPali~\cite{hpccolpali2025} prunes vectors and stores each one in a single byte, and
PULSAR~\cite{pulsar2026} pools vectors and keeps only the sign of each dimension. None of them measures how a budget
is best split between bits and vectors. NeoMME~\cite{neomme2026} comes closest to our question. It reports bytes for several mixes
of pooling with 8-bit or 1-bit quantisation, but only for its own encoders.

\paragraph{Fewer dimensions.} MetaEmbed and MM-Matryoshka train retrievers whose number of
vectors or dimensions, respectively, can be set after training~\cite{metaembed2026,mmmatryoshka2026}. Both require training a new embedding model; we instead compress the index of an existing retriever and keep its
\val{dim} dimensions.

\section{Experimental Setup}
\label{sec:setup}
\label{sec:methods}

We run two experiments, both at a fixed number of bytes per page. The first keeps the method fixed and varies the
split between centroid count and bits per dimension (\autoref{fig:bits}). The second tests whether published methods designed to keep
fewer vectors or to store fewer bits do better than the basic tools the first uses, k-means and simple bit reduction (\autoref{tab:methods}). We
also repeat the first experiment with a second retriever and on two harder benchmarks, to test whether its result
depends on either (\autoref{tab:general}).

Both experiments use ColPali v1.3~\cite{colpalicard} on ViDoRe v1 (\val{nqvone} queries in English and French, over
\val{nsubvone} subsets). ViDoRe~\cite{colpali2024} is a benchmark for retrieving document pages from their images,
introduced with ColPali and commonly used to test compressors for late-interaction
retrievers~\cite{glie2026,lightcolpali2025,sap2026,docpruner2025}. We report nDCG@5~\cite{jarvelin2002ndcg} times 100
(``points''), averaged over subsets. Each comparison has a 95\% paired bootstrap confidence interval (CI; \val{nboot}
resamples of the queries within each subset, then averaged over subsets).

We compare methods at a fixed \emph{budget}, the number of bytes each page may use. We test \B{256}, \KB{1}
(GLIE's main setting) and \KB{4}, plus \KB{16} to show where the trade-off ends. We count every byte needed to score a
page, with no padding, including anything extra a method stores, such as a centroid ID or a norm. A method meets a
budget if it uses at most 1.02 times that many bytes per page. This slack allows for GLIE's own count of
\B{\val{glieBytesKfour}} for four vectors, which adds a norm and a count to each vector. Data shared by the whole
corpus, such as codebooks and GLIE's 415K-parameter decoder and refiner~\cite{glie2026}, is not counted per page.
Neither are page IDs or search structures such as ANN graphs, which can grow with the number of vectors. Queries stay
at full precision.

In the first experiment, we compress every page in two steps. First k-means (scikit-learn, k-means++, best of 2 runs,
seed 0) merges its vectors into centroids. Then each centroid is stored at 16, 8, 4, 2 or 1 bits per dimension, with as
many centroids as the budget allows. At 1 bit we keep the sign of each dimension (binary quantisation). At 2, 4 or 8
bits we round each value to the nearest of 4, 16 or 256 evenly spaced levels and store the level's index (uniform
scalar quantisation). The spacing between levels is set once for the whole corpus, to minimise the squared rounding
error, so it is not stored with each vector. Each k-means centroid is the average of several unit-length page vectors,
so it is shorter than length 1, therefore, as GLIE does~\cite{glie2026}, we rescale every centroid to length 1. At
2--8 bits we also rescale each vector after decoding it at search time, so no norm is stored. At 1 bit rescaling has
no effect, since it leaves the signs unchanged.

We also repeat the bf16-versus-1-bit comparison with a second retriever, ColQwen2 v1.0~\cite{colqwen2card}, and on
two harder benchmarks, ViDoRe v2~\cite{vidorev2} and the public subsets of ViDoRe v3~\cite{vidorev3}.

The second experiment compares published compressors with a \emph{reference}, k-means then 1 bit, the simplest
training-free way to reduce both the number of vectors and the bits per dimension. We use it as a point of comparison. Each published method uses its released code or the rule its paper states.
\begin{itemize}
\item \emph{Fewer vectors only, as published.} GLIE's released checkpoints~\cite{gliecode} store a few bf16 vectors
  per page and use a shared decoder that regenerates vectors to re-rank the top candidates.
\item \emph{A published way to keep fewer vectors, then 1 bit,} so that each method keeps 16 times as many vectors
  as it could in bf16. We test GLIE's vectors (its 16- and 64-vector checkpoints, before the decoder), token
  pooling~\cite{tokenpooling2024} with Ward linkage, Light-ColPali's~\cite{lightcolpali2025} training-free merging in
  GLIE's implementation, SAP~\cite{sap2026} and DocPruner~\cite{docpruner2025} (\autoref{sec:related}). For DocPruner
  we keep the highest-scoring vectors that fit the budget instead of using its adaptive threshold. The SAP paper
  evaluates SAP and DocPruner when they keep 5 to 90\% of a page's vectors. At \KB{1}, 1 bit leaves room for 64 of
  ColPali's \val{nvec} vectors per page (\val{keep-mid}\%), inside that range. At \B{256} it leaves room for 16
  (\val{keep-small}\%), so there the two pruning methods run below the range they were evaluated in.
\item \emph{k-means, then a published way to store fewer bits.} We test ColBERTv2's residual
  compression~\cite{colbertv2} at 1 and 2 bits per dimension, and PQ~\cite{jegou2011pq} with 32 one-byte IDs per
  vector, its codebooks trained on the other ViDoRe v1 subsets (\autoref{sec:related}).
\item \emph{Fewer bits only.} All \val{nvec} vectors of a page are kept. Even at 1 bit per dimension they would take
  about \KB{16}, so each vector is stored as codebook IDs instead. At \KB{1} it is one byte, the ID of its nearest
  centroid in a 256-entry codebook, as in HPC-ColPali~\cite{hpccolpali2025}. At \KB{4} it is four one-byte PQ IDs.
\end{itemize}

\section{Results}
\label{sec:results}

\paragraph{Bits against vectors.} At equal bytes, many centroids with few bits beat a few bf16 centroids at every
budget up to \KB{4} (\autoref{fig:bits}). Up to \KB{1}, every halving of the bits, which doubles the number of
centroids, raises nDCG@5, so 1-bit centroids score highest. At \B{256} and \KB{1} they score \val{v1-d116-256-u} and
\val{v1-d116-1024-u} points above bf16. At \KB{4}, \val{v1-best-4096}-bit centroids score highest, but only
\val{v1-d21-4096-u} points above 1 bit (\val{v1-d21ci-4096}), and bf16 trails 1 bit by \val{v1-d116-4096-u}. Only at
\KB{16} do \val{v1-best-16384}-bit centroids score highest. 1-bit centroids even beat bf16 centroids given four times
the bytes, by \val{v1-cross-256-u} points (\val{v1-crossci-256}) at \B{256} against \KB{1}, and
\val{v1-cross-1024-u} (\val{v1-crossci-1024}) at \KB{1} against \KB{4}.

\begin{table}[t]
\centering
\caption{Bits against vectors beyond the main setting (k-means, nDCG@5 $\times$100):
a few vectors in bf16 against 16 times as many at 1 bit, at equal bytes. Bold: the better of the two.
Unc.: no compression.
Every 95\% interval for $\Delta$ excludes zero; the smallest lower bound is 3.6 points.}
\label{tab:general}
\scriptsize
\setlength{\tabcolsep}{3.2pt}
\begin{tabular}{@{}ll r rrr rrr rrr@{}}
\toprule
& & & \multicolumn{3}{c}{256\,B per page} & \multicolumn{3}{c}{1\,KB per page} & \multicolumn{3}{c}{4\,KB per page} \\
\cmidrule(lr){4-6}\cmidrule(lr){7-9}\cmidrule(l){10-12}
Retriever & Benchmark & Unc. & bf16 & 1 bit & $\Delta$ & bf16 & 1 bit & $\Delta$ & bf16 & 1 bit & $\Delta$ \\
\midrule
ColPali & ViDoRe v1 & 83.9 & 58.0 & \textbf{71.8} & $+$13.8 & 66.3 & \textbf{78.9} & $+$12.6 & 75.5 & \textbf{81.5} & $+$6.0 \\
ColQwen2 & ViDoRe v1 & 88.4 & 58.3 & \textbf{78.2} & $+$19.9 & 70.9 & \textbf{85.0} & $+$14.1 & 81.3 & \textbf{87.2} & $+$5.9 \\
ColPali & ViDoRe v2 & 55.0 & 27.1 & \textbf{42.8} & $+$15.8 & 31.7 & \textbf{45.8} & $+$14.1 & 45.5 & \textbf{51.2} & $+$5.7 \\
ColPali & ViDoRe v3 & 46.4 & 27.5 & \textbf{35.9} & $+$8.4 & 31.9 & \textbf{41.7} & $+$9.8 & 39.5 & \textbf{44.0} & $+$4.5 \\
\bottomrule
\end{tabular}
\end{table}

\paragraph{Other retrievers and benchmarks.} In every setting and at every budget, 1-bit centroids beat bf16
centroids, by \val{gen-dmin} to \val{gen-dmax} points (\autoref{tab:general}).

\begin{table}[t]
\centering
\caption{Published compressors at equal bytes (ColPali, ViDoRe v1, nDCG@5 $\times$100).
Vec.: vectors kept per page. Bold: highest nDCG at each budget. $\Delta$: difference from the reference at the same budget;
$^\dagger$: its 95\% interval contains zero (all half-widths $\le$ 2.1 points).
GLIE has no released model with 1 or 256 vectors, so two cells are empty.}
\label{tab:methods}
\scriptsize
\setlength{\tabcolsep}{2.6pt}
\begin{tabular}{@{}l rrr rrr rrr@{}}
\toprule
& \multicolumn{3}{c}{256\,B per page} & \multicolumn{3}{c}{1\,KB per page} & \multicolumn{3}{c}{4\,KB per page} \\
\cmidrule(lr){2-4}\cmidrule(lr){5-7}\cmidrule(l){8-10}
Method & Vec. & nDCG & $\Delta$ & Vec. & nDCG & $\Delta$ & Vec. & nDCG & $\Delta$ \\
\midrule
k-means, 1 bit (reference) & 16 & 71.8 &  & 64 & 78.9 &  & 256 & 81.5 &  \\
\midrule
\multicolumn{10}{@{}l}{\emph{Fewer vectors only, as published}} \\
GLIE (bf16 + decoder)~\cite{glie2026} & -- & -- &  & 4 & 68.2 & $-$10.7 & 16 & 76.5 & $-$5.0 \\
\multicolumn{10}{@{}l}{\emph{Published way to keep fewer vectors, then 1 bit}} \\
GLIE's vectors & 16 & \textbf{72.3} & $+$0.5$^\dagger$ & 64 & \textbf{79.2} & $+$0.3$^\dagger$ & -- & -- &  \\
Token pooling (Ward)~\cite{tokenpooling2024} & 16 & 70.8 & $-$1.0 & 64 & 78.2 & $-$0.7$^\dagger$ & 256 & \textbf{81.8} & $+$0.3$^\dagger$ \\
Light-ColPali merging~\cite{lightcolpali2025} & 16 & 60.5 & $-$11.3 & 64 & 74.0 & $-$4.9 & 256 & 81.5 & 0.0$^\dagger$ \\
SAP~\cite{sap2026} & 16 & 55.8 & $-$16.0 & 64 & 72.5 & $-$6.3 & 256 & 79.5 & $-$2.0 \\
DocPruner~\cite{docpruner2025} & 16 & 47.2 & $-$24.7 & 64 & 63.8 & $-$15.1 & 256 & 76.2 & $-$5.3 \\
\multicolumn{10}{@{}l}{\emph{k-means, then published way to store fewer bits}} \\
ColBERTv2 residual, 1 bit~\cite{colbertv2} & 15 & 69.4 & $-$2.4 & 60 & 78.0 & $-$0.8$^\dagger$ & 238--240 & 80.9 & $-$0.6$^\dagger$ \\
ColBERTv2 residual, 2 bits~\cite{colbertv2} & 7 & 67.2 & $-$4.7 & 31 & 76.4 & $-$2.4 & 124--125 & 81.6 & $+$0.1$^\dagger$ \\
PQ, 32\,B per vector~\cite{jegou2011pq} & 8 & 69.7 & $-$2.1 & 32 & 77.7 & $-$1.2 & 130 & 81.2 & $-$0.3$^\dagger$ \\
\multicolumn{10}{@{}l}{\emph{Fewer bits only}} \\
All vectors, 1\,B or 4\,B each & -- & -- &  & 1,031 & 21.1 & $-$57.8 & 1,031 & 71.1 & $-$10.4 \\
\bottomrule
\end{tabular}
\end{table}

\paragraph{GLIE as published.} Compared at the same number of vectors, GLIE beats bf16 k-means. With four vectors
each, it scores \val{v1-glie-km16-1024-u} points (\val{v1-glie-km16ci-1024}) higher. Compared at the same number of
bytes, the order reverses (\autoref{tab:methods}). Four bf16 vectors fill \KB{1}, where the reference fits 64
centroids at 1 bit, and there GLIE scores \val{v1-ref-glie-1024-u} points (\val{v1-refci-glie-1024}) below the
reference. At \KB{4} the gap is \val{v1-ref-glie-4096-u}. To find out whether this gap comes from the vectors GLIE
chooses or from how it spends its bytes, we store the vectors of GLIE's 64-vector checkpoint at 1 bit, which also fills
\KB{1}. They score \val{v1-glie-self-1024-u} points (\val{v1-glie-selfci-1024}) above GLIE as published and tie with
the reference. The gap therefore comes from how GLIE spends \KB{1}, on 4 vectors at 16 bits instead of 64 at 1 bit.

\paragraph{Keeping fewer vectors, then 1 bit.} With 1 bit per dimension, methods that merge vectors, averaging
groups of them into one, do better than pruning methods, which keep some of a page's vectors and drop the rest. The
reference, Ward pooling and GLIE's vectors are within \val{avg-spread} points of one another at every budget, while SAP
and DocPruner, which prune using the encoder's attention, trail the reference by \val{v1-ref-sap-1024-u} and
\val{v1-ref-eos-1024-u} points at \KB{1}. The one merging method that falls behind is Light-ColPali's, which trails the
reference by \val{v1-ref-merge-256-u} points at \B{256} and \val{v1-ref-merge-1024-u} at \KB{1}, and ties at \KB{4}.

\paragraph{Storing fewer bits.} Storing each centroid more precisely than its signs does not pay off. With 2-bit
residuals, only \val{k-res2-1024} centroids fit in \KB{1}, instead of 64 at 1 bit. At \KB{1}, ColBERTv2's residual
compression, at 1 or 2 bits, and PQ all score between \val{bitcut-min-1024} and \val{bitcut-max-1024} points below the
reference. Keeping every vector and reducing only the bits does far worse. All \val{nvec} vectors at one byte each
score \val{v1-hpc-1024} at \KB{1}, \val{v1-ref-hpc-1024-u} points below the reference, and at four bytes each with PQ
they score \val{v1-hpc-4096} at \KB{4}, \val{v1-ref-hpc-4096-u} points below.

\paragraph{Limitations.} We test visual document retrieval with \val{dim}-dimensional retrievers and count
storage only. At \KB{1}, 64 vectors at 1 bit need 16 times as many MaxSim comparisons as 4 in bf16, trading query time for retrieval quality.

\section{Conclusion}
\label{sec:conclusion}

At a fixed number of bytes per page, it is better to store more vectors at fewer bits each than fewer vectors at more
bits each. Up to \KB{4} per page, the best balance is tens to hundreds of vectors at 1--2 bits each. Work on
multi-vector compression should report bytes per page, not only vectors, and compare against k-means with 1-bit
centroids, which reduces both and needs no training.

\paragraph{Disclosure of AI use.}
AI assistants have been used during code development and creation of parts of the paper.

\bibliographystyle{splncs04}
\bibliography{refs}

\end{document}